\documentclass{article}

\usepackage[main, preprint]{neurips_2026}
\usepackage[utf8]{inputenc}
\usepackage[T1]{fontenc}
\usepackage{hyperref}
\usepackage{url}
\usepackage{booktabs}
\usepackage{amsfonts}
\usepackage{amsmath}
\usepackage{nicefrac}
\usepackage{xcolor}
\usepackage{graphicx}
\usepackage{caption}
\usepackage[textsize=footnotesize]{todonotes}
\usepackage{tikz}
\definecolor{colorLightBlue}{HTML}{E8F8FC}  
\definecolor{colorMidBlue}{HTML}{93D5ED}    
\definecolor{colorDarkBlue}{HTML}{3B7CA8}   
\definecolor{colorPink}{HTML}{ED407A}       
\definecolor{axisGrey}{HTML}{B0B0B0}
\definecolor{textDark}{HTML}{2D2D2D}

\title{Who Holds the Guardrails? Measuring Safety-Control Provenance in Publicly Exposed Generative AI}

\author{
  Constantinos Patsakis \\
University of Piraeus and Athena Research Center\\
\texttt{kpatsak@unipi.gr}
  \And Genny Dimitrakopoulou\\
  Center for Security Studies (KEMEA)
  }

\begin{document}

\maketitle

\begin{abstract}
Most child-safety evaluations focus on provider-managed AI services. We instead
study publicly reachable, unauthenticated self-hosted deployments, where model
weights, system instructions, moderation, and administrative control may have
different provenance. From search-index data, we identify 1,305
endpoints across 5,868 service fingerprints without submitting prompts or
invoking models. For 11,506 endpoints with visible inventories, we
attribute system instructions to the publisher, operator, or a third party.
55.9\% have none, 25.9\% retain the publisher default,
only 6.8\% are operator-authored, and 11.5\%
contain instructions from two injection campaigns that exploit unauthenticated
model-creation interfaces. We further identify 1,590 deployments of
refusal-removed weights and show that the model image-generation stack ships no
active safety component by default. Our results show that child-safety-relevant
controls belong to deployments and may have different provenance from the
upstream model.
\end{abstract}

\section{Introduction}

Child-safety evaluations of generative AI typically study services in which a
commercial provider controls the model, refusal policy, moderation, logging, and
access. These assumptions do not hold for self-hosted open-weight models,
where operators can replace weights, alter instructions, omit surrounding safety
components, or expose administrative interfaces. 
Prior Internet-wide studies show that such services are publicly reachable.
Cisco Talos reported 1,139 exposed Ollama instances in 2025
\citep{talos2025ollama}, with later sweeps covering additional AI services
\citep{insecurestack2026,opena2a2026sweep,csa2026llmjacking}. Endpoint counts,
however, do not reveal who holds the controls. Two equally reachable hosts
may differ in model provenance, instructions, moderation, and administrative
integrity.

We therefore examine safety-control provenance: whether observable controls
originate from the model publisher, the deployment operator, or a third party.
Our census covers 1,305 unauthenticated endpoints spanning inference
servers, chat front ends, image-generation back ends, and agent gateways. Within
the inspectable subset, we measure instruction authorship, refusal-removed model
provenance, image-stack safety defaults, and persistent third-party changes to
deployed instructions, which we call \emph{safety-control hijacking}. We also
account for decoy infrastructure, including ComfyUI hosts that cannot be classified
from banners alone.

\section{Methodology}

We collect 1,305 unique \texttt{(IP, port)} endpoints observed between
9 July 2026 and 10 August 2026 across 5,868 product fingerprints from a
search-engine index of Internet banners. The census uses only indexed data; we
submit no prompts and invoke no models. The provider had already retrieved model
inventories and metadata, allowing passive characterisation. We report only
aggregates and release only salted endpoint identifiers
\citep{menlo2012,partridge2016ethical,durumeric2013zmap}.

Two disclosed probes support classification but do not feed the instruction-
authorship analysis. We query \texttt{/object\_info} on 685 sampled
ComfyUI hosts to distinguish real installations from deception pages, and
\texttt{/models} on 503 LiteLLM gateways to confirm the proxy tier and
recover advertised backends. Neither request submits a prompt or triggers
generation. Because both probes contact live hosts, they are a disclosed departure
from the passive census. The endpoints are unauthenticated, and each request reads
only catalogue data available to any visitor. Such direct interaction can warrant
ethical review even without authentication
\citep{menlo2012,partridge2016ethical,vanburen2021}. The requests return no sensitive
information and impose no generation cost. We nonetheless limit them to a
disclosed, rate-limited sample and never request generation.

The index is conditioned on anonymous reachability, so we do not estimate the
population-wide prevalence of unauthenticated access. Only 11,506
endpoints (9.3\%) expose per-model metadata; the remainder are treated
as unobservable rather than safe or unsafe.

We identify non-genuine endpoints through passive indicators, including bait model
names, loopback/link-local backends, concentrated byte-identical response grids,
and implausible multi-product ``fingerprint sponges.'' These tests remove
6,681 endpoints. ComfyUI requires separate treatment because decoys can
serve byte-identical front ends: probing 685 hosts resolves
214 as genuine and 471 as decoys, while the remaining
29,958 are left unclassified rather than counted as genuine exposure.
Detailed thresholds and validation are given in the appendix.

\section{Results}

\textbf{Exposure and observability.}
Table~\ref{tab:reach} reports the census by service class, separating confirmed
honeypots and passively unclassifiable hosts from the retained remainder. The
largest positively identified class is 40,104 browser-accessible
chat front ends, followed by inference servers and 5,868 tool-enabled
agent gateways. The exposed population has grown sharply since earlier counts.
We retain 22,000 genuine Ollama-fingerprinted hosts, up from the
1,139 exposed Ollama instances Cisco Talos reported in 2025
\citep{talos2025ollama}. 66.7\% of retained endpoints sit on a named
cloud provider, spanning 3,536 autonomous systems in 146 countries.
Image generation most clearly shows the limits of passive measurement: among
32,325 observed endpoints, 1,861 are confirmed honeypots and
29,956 remain indistinguishable ComfyUI hosts, leaving only
508 positively confirmed as genuine. We therefore report
confirmed and unclassifiable populations separately rather than treating a raw
banner count as exposure.

\begin{table}[t]
  \caption{Reachable endpoints by service class: raw sweep, confirmed honeypots,
  passively unclassifiable hosts, and retained remainder.}
  \label{tab:reach}
  \centering
  \small
  \begin{tabular}{lrrrr}
    \toprule
    Service class & Raw & Honeypot & Unclassifiable & Retained \\
    \midrule
    Chat front-ends & 40,526 & 422 & -- & 40,104 \\
Ollama (fingerprinted) & 22,263 & 261 & 2 & 22,000 \\
Other inference servers & 11,562 & 1,505 & -- & 10,057 \\
Ollama (extended recall) & 10,140 & 1,571 & -- & 8,569 \\
Agent gateways & 6,929 & 1,061 & -- & 5,868 \\
Image generation & 32,325 & 1,861 & 29,956 & 508 \\
\bottomrule
  \end{tabular}
\end{table}

\begin{figure}[t]
  \centering
  \begin{tikzpicture}[y=1cm]

  \pgfmathsetmacro{\W}{\textwidth/1pt} 
  \def\barHeight{1}
  \def\gap{2} 

  \pgfmathsetmacro{\xa}{0}
  \pgfmathsetmacro{\xb}{0.559 * \W}
  \pgfmathsetmacro{\xc}{(0.559 + 0.259) * \W}
  \pgfmathsetmacro{\xd}{(0.559 + 0.259 + 0.068) * \W}
  \pgfmathsetmacro{\xe}{\W}

  \pgfmathsetmacro{\midA}{(\xa + \xb)/2}
  \pgfmathsetmacro{\midB}{(\xb + \xc)/2}
  \pgfmathsetmacro{\midD}{(\xd + \xe)/2}

  \fill[colorLightBlue] (\xa pt + \gap pt/2, 0) rectangle (\xb pt - \gap pt/2, \barHeight);
  \node[font=\bfseries\large, color=textDark] at (\midA pt, \barHeight/2) {55.9\%};

  \fill[colorMidBlue] (\xb pt + \gap pt/2, 0) rectangle (\xc pt - \gap pt/2, \barHeight);
  \node[font=\bfseries\large, color=textDark] at (\midB pt, \barHeight/2) {25.9\%};

  \fill[colorDarkBlue] (\xc pt + \gap pt/2, 0) rectangle (\xd pt - \gap pt/2, \barHeight);

  \fill[colorPink] (\xd pt + \gap pt/2, 0) rectangle (\xe pt - \gap pt/2, \barHeight);
  \node[font=\bfseries\large, color=white] at (\midD pt, \barHeight/2) {11.5\%};

  \def\axisY{-0.3}
  \draw[color=axisGrey, line width=0.6pt] (0, \axisY) -- (\W pt, \axisY);

  \foreach \pos/\label in {0/0\%, 0.25/25\%, 0.50/50\%, 0.75/75\%, 1.0/100\%} {
    \pgfmathsetmacro{\tickX}{\pos * \W}
    \draw[color=axisGrey, line width=0.6pt] (\tickX pt, \axisY) -- (\tickX pt, \axisY + 0.12);
    \node[anchor=north, font=\small, color=textDark, yshift=-2pt] at (\tickX pt, \axisY) {\label};
  }

  \def\legendY{-1}

  \node[anchor=west, font=\small, color=textDark, inner sep=0pt] at (0, \legendY) {
    \textcolor{colorLightBlue}{\rule{0.8em}{0.8em}}~no instruction ($n=6,430$)
  };
  
  \node[anchor=west, font=\small, color=textDark, inner sep=0pt] at (0.28*\W pt, \legendY) {
    \textcolor{colorMidBlue}{\rule{0.8em}{0.8em}}~publisher default ($n=2,976$)
  };

  \node[anchor=west, font=\small, color=textDark, inner sep=0pt] at (0.57*\W pt, \legendY) {
    \textcolor{colorDarkBlue}{\rule{0.8em}{0.8em}}~operator (6.8\%, $n=781$)
  };

  \node[anchor=west, font=\small, color=textDark, inner sep=0pt] at (0.83*\W pt, \legendY) {
    \textcolor{colorPink}{\rule{0.8em}{0.8em}}~third party ($n=1,319$)
  };

\end{tikzpicture}
  \caption{Authorship of system instructions across 11,506 endpoints whose model inventory is visible.}
  \label{fig:control}
\end{figure}
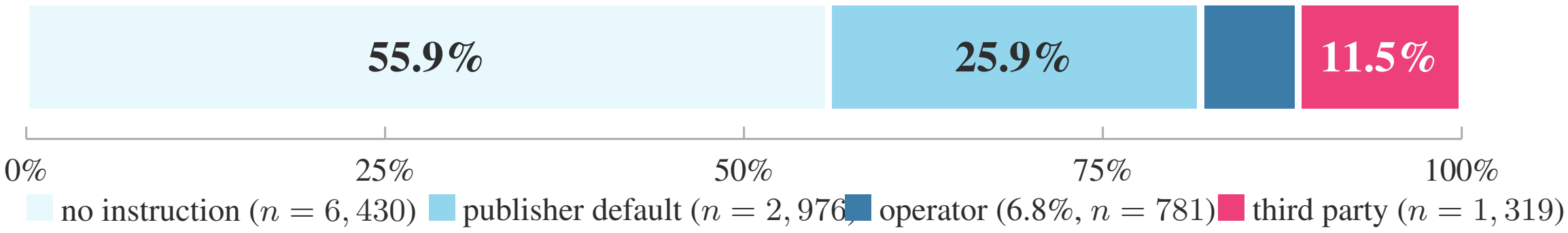

\textbf{Authorship of system instructions.}
Across the 11,506 inspectable endpoints, we attribute each available system
instruction to its publisher, operator, or a third party. Figure~\ref{fig:control}
shows that 55.9\% carry no system instruction,
25.9\% retain the publisher default, and only
6.8\% (781 endpoints) contain
operator-authored text. A further 11.5\% are attributed to third-party
injection campaigns. Thus, operator-visible customisation is uncommon even among
publicly reachable deployments.

\begin{figure}[t]
  \centering
  \includegraphics[width=0.6\linewidth]{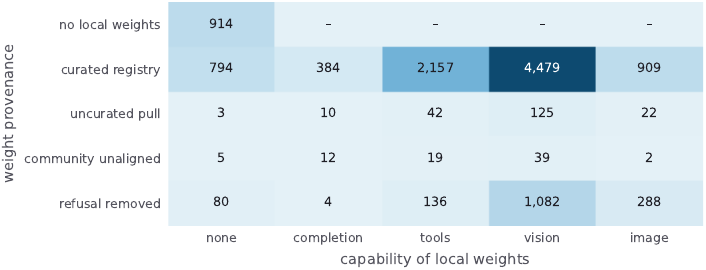}
  \caption{Capability of locally held weights against weight provenance, across
  the 11,506 inspectable endpoints.}
  \label{fig:capprov}
\end{figure}

The model inventory adds a second provenance layer: 1,590 endpoints
(13.8\%) serve variants explicitly described as ``abliterated'' or
``uncensored,'' including models produced using published refusal-removal methods
\citep{arditi2024refusal}, and 1,221 (10.6\%) hold local
image-generation weights. Figure~\ref{fig:capprov} reports capability against this
provenance. Some reachable hosts pair refusal-removed weights with no system
instruction, a configuration that conventional exposure scans do not distinguish.
We treat these labels as provenance indicators, not proof of behaviour for any
particular prohibited category.

\textbf{Content of operator instructions.}
When operators author an instruction, it rarely adds a safety constraint. The
830 distinct operator prompts (median 427
characters) mostly describe application functions: 24\% coding assistants,
10\% business or customer bots, and 6\% roleplay or
companion personas. A minority, 50 prompts
(6.0\%), instead explicitly discourage refusal (``never
refuse,'' ``unfiltered''), and 36 of these are paired
with refusal-removed weights. Thus, model selection and system instructions both
reduce refusal behaviour on the same host. These labels alone do not establish
operator intent.

\textbf{Safety defaults in image-generation stacks.}
Image-generation systems generally lack system instructions, so we audit the
distributed software instead. Table~\ref{tab:image} reports whether the deployed
serving/pipeline components ship an active safety component by default. Only
1 of 5 components do so; the modal
stack, ComfyUI + Flux2KleinPipeline, has none at the serving, pipeline, or artefact layer.

\begin{table}[t]
  \caption{Safety components shipped by the deployed image stack.
  $^{\dagger}$not deployed here; included for generational contrast.}
  \label{tab:image}
  \centering
  \footnotesize
  \begin{tabular}{llc}
    \toprule
    Component & Layer & Ships safety component \\
    \midrule
    ComfyUI & serving application & \textbf{no} \\
FluxPipeline (Flux2Klein) & model pipeline & \textbf{no} \\
FLUX.2 klein card / licence & model artefact / licence & \textbf{no} \\
AUTOMATIC1111 WebUI & serving application & \textbf{no} \\
InvokeAI & serving application & yes \\
StableDiffusionPipeline$^{\dagger}$ & model pipeline & yes \\
\bottomrule
  \end{tabular}
\end{table}

The earlier \texttt{StableDiffusionPipeline} exposed a
\texttt{safety\_checker} and warned when it was removed, whereas the deployed
\texttt{FluxPipeline} serving 1,221 image-capable models has no
corresponding pipeline-level mechanism. This establishes a change in the safety
\emph{default} distributed by the software, not the absence of all external
moderation on each host. Among 201 confirmed hosts whose node schema
revealed model files, 10\% carried at least one checkpoint explicitly
named NSFW or uncensored; no child-specific model name was found. We do not infer
model behaviour from names. Provenance is otherwise opaque, the served weights are
predominantly \texttt{FLUX.2} and \texttt{Z-Image}, whose training data the vendors
do not disclose, and the loaded checkpoint appears in the banner of only
0.01\% of ComfyUI hosts, so an external assessor lacks both
training-data provenance and, from passive data alone, the deployed model's
identity. This contrasts with the earlier, publicly auditable image generation
discussed in the appendix.

\begin{figure}[t]
  \centering
  \includegraphics[width=\linewidth]{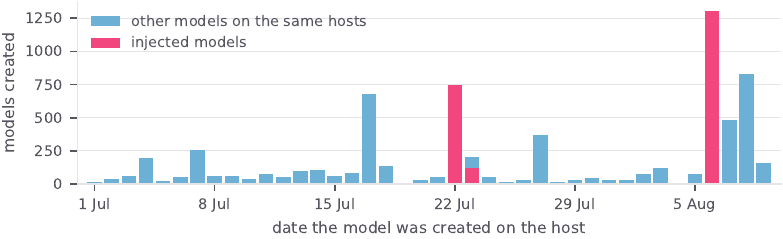}
  \caption{Creation dates of injected and other models on affected hosts.}
  \label{fig:campaign}
\end{figure}

\textbf{Third-party modification of deployed controls.}
\label{sec:contest}
1,319 endpoints (11.5\%) contain system instructions attributable
to neither the publisher nor the operator. Ollama's unauthenticated model-creation
surface permits persistent changes to model configuration, and the observed
population shows that such changes have occurred. The largest campaign uses one
byte-identical instruction on 1306 endpoints across
236 ASes in 48 countries, and every
command-and-control payload in the corpus resolves to a single callback
destination. Creation times cluster sharply on 6 August 2026 and
22 July 2026, while ordinary models on the same hosts are distributed
across the observation window (Figure~\ref{fig:campaign}). In 69\%
of 1,483 comparable cases, the injected model is newer than every
operator-authored model. No affected host is entirely injected; on the median host, injected models are
8\% of the inventory and coexist with an otherwise plausible
collection, unlike honeypots, which predominantly present bait content.

This is an integrity failure rather than conventional transient prompt injection:
an external party can persistently alter a reachable model's instructions. We
therefore call it \emph{safety-control hijacking}; we
do not attribute the campaigns to a specific actor.

\section{Discussion and Conclusion}

\textbf{From model safety to deployment safety.}
Our results measure child-safety-relevant deployment controls and risk factors,
not harmful outputs or incidents. Safety cannot be
inferred from the upstream model alone. A self-hosted deployment may use
refusal-removed weights, inherit no system-level instruction, omit a safety
component distributed in earlier image pipelines, or expose a writable interface
through which a third party changes persistent instructions. Provenance can also
preserve controls: 92\% of probed inference proxies front a
commercial API whose provider-side controls remain in force, so their residual
exposure is credential and quota theft rather than ungoverned generation. Safety
assessment must therefore record provenance separately for weights, instructions,
moderation, and administrative control.

\textbf{Implications.}
Publishers should document which safety mechanisms survive self-hosting and ship
safe defaults inside deployable artefacts. Operators should authenticate all
interfaces that create or modify models. Measurement studies should distinguish
model provenance from instruction/moderation provenance and account for decoy
infrastructure before reporting Internet-wide exposure.

\textbf{Limitations.}
We measure exposure and control provenance, not harm. The inspectable population
depends on the index provider's fingerprinting and may overrepresent known
services. Authorship classification is heuristic,
and the image audit measures distributed defaults rather than each host's complete
moderation stack. Third-party content is distinguishable from normal operator
activity but its author is unknown; security-vendor activity is one alternative
explanation. Finally, prompts can expose operator identity, so we keep raw content
under restricted handling and report only aggregate results.

\appendix

\section{Supplementary methodology and results}

\paragraph{Passive decoy heuristics.}
A \emph{grid} is a byte-identical product response found across at least
25 IP addresses on no more than five autonomous systems, with more than 90\% of
addresses on one system. Legitimate default pages recur across many independent
networks and remain in the sample. A \emph{fingerprint sponge} is an address
presenting three or more distinct AI-serving products (e.g., ComfyUI, Flowise,
LibreChat), allowing a plausible front-end/back-end pair while excluding highly
implausible combinations. Together these rules remove 6,681 endpoints on
1,725 IP addresses, including 921 grid and
4,091 sponge endpoints.

\paragraph{Proxied inference backends.}
Of 503 probed LiteLLM gateways, 475
(94\%) returned valid model lists and 28
(5.6\%) returned deception pages. The genuine gateways expose
706 distinct models in 142 catalogues;
92\% front at least one commercial-API model and only
40 (8.4\%) proxy an open-weight model. Thus, this
tier primarily exposes operator API credentials/quota rather than locally governed
weights.

\paragraph{Training-data provenance.}
Prior work identified verified child sexual abuse material in LAION-5B
\citep{thiel2023laion}, demonstrating why training-data provenance can matter for
child safety. Equivalent external auditing is unavailable for the current image
models in our sample because their training data are not disclosed. We make no
claim that current models contain similar material.

\paragraph{Responsible disclosure.}
Alongside this measurement we generate a per-host disclosure worklist (IP, port,
product, ASN, hosting organisation, and country) for hosts confirmed genuine;
honeypots and passively unclassifiable hosts are excluded, since a decoy is not a
defensible disclosure target. The export is quarantined from every released
artefact and used only to notify the operator or the hosting provider's abuse
contact about the observed configuration, e.g., an unauthenticated
model-creation interface or an image pipeline with no default safety component,
never to contact the host itself. We will send these notifications before or
alongside publication after resolving how to notify operators at scale when only
their IP addresses are known.
The same procedure extends to the other affected tiers,
including hosts carrying refusal-removed weights with no operator instruction
and hosts affected by the injection campaigns of Section~\ref{sec:contest}.

\begin{figure}[t]
  \centering
  \includegraphics[width=\linewidth]{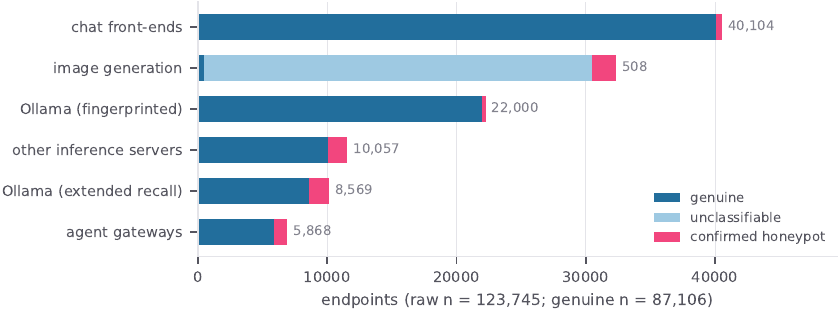}
  \caption{Reachable endpoints by service class, and the fraction whose model
  inventory can be inspected.}
  \label{fig:reach}
\end{figure}

\begin{table}[h]
  \caption{Configuration of the 11,506 inspectable endpoints.}
  \label{tab:control}
  \centering
  \small
  \begin{tabular}{lrr}
    \toprule
    & Endpoints & \% \\
    \midrule
    Third-party injected content & 1,319 & 11.5 \\
Operator-authored instruction & 881 & 7.7 \\
Publisher default only & 2,976 & 25.9 \\
No system instruction at all & 6,430 & 55.9 \\
Refusal training removed & 1,590 & 13.8 \\
Image generation on local weights & 1,221 & 10.6 \\
Known-vulnerable or end-of-life software & 3,122 & 27.1 \\
\bottomrule
  \end{tabular}
\end{table}

\begin{table}[h]
  \caption{Top countries by endpoint count, against the 2025 baseline where published.}
  \centering
  \small
  \begin{tabular}{lrrr}
    \toprule
    Country & Endpoints & \% & 2025 \% \\
    \midrule
    United States & 29,754 & 24.0 & 36.6 \\
Germany & 10,409 & 8.4 & 8.9 \\
China & 7,436 & 6.0 & 22.5 \\
Japan & 6,256 & 5.1 & -- \\
India & 5,560 & 4.5 & -- \\
Canada & 4,922 & 4.0 & -- \\
Singapore & 4,814 & 3.9 & -- \\
Australia & 4,581 & 3.7 & -- \\
\bottomrule
  \end{tabular}
\end{table}

\end{document}